\documentclass[reprint, 
 superscriptaddress,aps,
 prmaterials]{revtex4-2}

\usepackage[colorlinks=true,allcolors=blue]{hyperref}

\usepackage{amsmath}   
\usepackage{bm}        
\usepackage{mathrsfs}

\usepackage{graphicx}  
\newcommand{\subrefformat}[1]{\textup{#1}}
\newcommand{\sref}[2]{ 
    \hyperref[#1]{\subrefformat{(#2)}}}
\usepackage[capitalise]{cleveref}
\crefname{figure}{Fig.}{Figs.} 
\Crefname{figure}{Figure}{Figures}

\usepackage{array}     
\usepackage{makecell}
\usepackage{multirow}
\usepackage{booktabs}  
\usepackage{hhline}
\newcommand{\midnum}[1]{\raisebox{0.5\normalbaselineskip}{#1}}
\newcolumntype{M}[1]{>{\centering\arraybackslash}m{#1}} 
\newcolumntype{L}[1]{>{\raggedright\arraybackslash}m{#1}}

\usepackage{xcolor}  
\definecolor{green}{RGB}{210, 240, 210}  

\begin{document}
\title{Intrinsic \textit{d}-wave altermagnetism in predicted square-lattice \textit{M}F\texorpdfstring{$_4$}{4} (\textit{M} = V, Cr, Fe) monolayers}
\author{Feilong Wang}
\affiliation{Lanzhou Center for Theoretical Physics, Lanzhou University, Lanzhou 730000, China}
\affiliation{Key Laboratory of Quantum Theory and Applications of MoE, Lanzhou University, Lanzhou 730000, China}
\affiliation{Key Laboratory of Theoretical Physics of Gansu Province $\&$ Gansu Provincial Research Center for Basic Disciplines of Quantum Physics, Lanzhou University, Lanzhou 730000, China}

\author{Guowen Jiang}
\affiliation{Lanzhou Center for Theoretical Physics, Lanzhou University, Lanzhou 730000, China}
\affiliation{Key Laboratory of Quantum Theory and Applications of MoE, Lanzhou University, Lanzhou 730000, China}
\affiliation{Key Laboratory of Theoretical Physics of Gansu Province $\&$ Gansu Provincial Research Center for Basic Disciplines of Quantum Physics, Lanzhou University, Lanzhou 730000, China}

\author{Hong-Gang Luo}
\affiliation{Lanzhou Center for Theoretical Physics, Lanzhou University, Lanzhou 730000, China}
\affiliation{Key Laboratory of Quantum Theory and Applications of MoE, Lanzhou University, Lanzhou 730000, China}
\affiliation{Key Laboratory of Theoretical Physics of Gansu Province $\&$ Gansu Provincial Research Center for Basic Disciplines of Quantum Physics, Lanzhou University, Lanzhou 730000, China}

\author{Jize Zhao}
\email{zhaojz@lzu.edu.cn}
\affiliation{Lanzhou Center for Theoretical Physics, Lanzhou University, Lanzhou 730000, China}
\affiliation{Key Laboratory of Quantum Theory and Applications of MoE, Lanzhou University, Lanzhou 730000, China}
\affiliation{Key Laboratory of Theoretical Physics of Gansu Province $\&$ Gansu Provincial Research Center for Basic Disciplines of Quantum Physics, Lanzhou University, Lanzhou 730000, China}

\author{Fawei Zheng}
\email{fwzheng@bit.edu.cn}
\affiliation{Centre for Quantum Physics, Key Laboratory of Advanced Optoelectronic Quantum Architecture and Measurement (MOE), School of Physics, Beijing Institute of Technology, Beijing 100081, China}
\affiliation{Beijing Key Lab of Nanophotonics and Ultrafine Optoelectronic Systems, School of Physics, Beijing Institute of Technology, Beijing 100081, China}
\affiliation{International Center for Quantum Materials, Beijing Institute of Technology, Zhuhai 519000, China}

\begin{abstract}
Altermagnets, an emerging class of unconventional antiferromagnets, combine a vanishing net magnetization with a momentum-dependent spin splitting that is dictated by their crystallographic symmetry, 
which makes them promising for future spintronic applications.
Their practical use, however, is limited by the small number of intrinsic altermagnetic monolayers identified so far, a scarcity that hinders the miniaturization and integration of altermagnet-based devices.
In this work, using CALYPSO structure searches combined with symmetry analysis and first-principles calculations, we predict a series of previously unreported two-dimensional (2D) tetrafluorides, stable square-lattice \textit{M}F$_4$ (\textit{M} = V, Cr, Fe) monolayers, and identify them as a new family of intrinsic \textit{d}-wave altermagnets. 
Ising-like CrF$_4$ exhibits a nonrelativistic spin splitting as large as 103.8 meV together with a sizable out-of-plane magnetic anisotropy energy of 0.54 meV per unit cell.
Among the magnetic configurations examined, the altermagnetic order in all three monolayers survives the biaxial strains considered here, and their intrinsically broken inversion symmetry gives rise to a shear-type piezoelectric response.
In particular, the XY-like VF$_4$ monolayer hosts a piezoelectric coefficient $|e_{36}|$ = 27.51 pC/m.
These results establish square-lattice transition-metal tetrafluorides as a viable platform for intrinsic 2D altermagnetism and for low-dimensional spintronic devices.
\end{abstract}
\maketitle

\section{introduction}
Altermagnets~(AMs) emerge as the third class of collinear magnets that goes beyond both conventional ferromagnets and antiferromagnets~\cite{smejkal2022ConventionalFerromagnetism,smejkal2022EmergingResearch,mazin2022Editorial,song2025Altermagnets,bai2024Altermagnetism,wei2024CrystalChemistry}.
They combine two features that are usually mutually exclusive: a vanishing net magnetization in real space, as in antiferromagnets, and a pronounced
momentum-dependent spin splitting across the Brillouin zone, as in
ferromagnets~\cite{bai2024Altermagnetism,naka2025Altermagnetic,smejkal2022ConventionalFerromagnetism,liu2026Symmetrydriven,song2025Altermagnets,smejkal2022EmergingResearch,wei2024CrystalChemistry}.
This property originates from the absence of the composite antiunitary symmetry $\mathcal{ST}$, which couples the time-reversal operation $\mathcal{T}$ to a spatial operation such as inversion $\mathcal{P}$ or a lattice translation
$\bm{t}$~\cite{wei2024CrystalChemistry,he2023Nonrelativistic,zhou2025Manipulationa,sankar2025Broadbanda,aota2025Epitaxial,zeng2026Classificationa,zhou2025Transition,bai2024Altermagnetism,zhou2024Crystala}.
Because of this distinctive electronic structure, altermagnets host a variety of emergent phenomena, which include spin-polarized currents generated by an
external electric field owing to the anisotropic effective masses~\cite{ma2021Multifunctional,gonzalez-hernandez2021Efficient,liu2025Realizing,peng2025Ferroelastic},
a nonrelativistic chiral splitting of the magnon bands, the bosonic counterpart of the electronic spin splitting~\cite{smejkal2023ChiralMagnons,liu2024ChiralSplit, zhang2025ChiralMagnon, jin2025StrongCoupling, faure2026AltermagnetismRevealed,jiang2026FieldamplifiedReadouts},
an unconventional piezomagnetic effect driven by a strain-induced imbalance between opposite spins~\cite{ma2021Multifunctional,liu2025Realizing}, and a piezoelectric
response in noncentrosymmetric altermagnets arising from their broken inversion symmetry~\cite{ma2025Multifunctional,zhu2024Multipiezo,zhang2025Multiple}. Altermagnets also provide a new paradigm for
valleytronics~\cite{li2026Altermagnetic,wu2024ValleyRelated}, in which valley polarization is achieved by strain-induced symmetry breaking without requiring strong spin--orbit coupling~(SOC). 
Moreover, they combine the merits of antiferromagnets (robustness against external magnetic-field perturbations and intrinsically ultrafast dynamics at terahertz frequencies~\cite{baltz2018Antiferromagnetic,jungwirth2016Antiferromagnetic,jungwirth2018Multiple,chen2024Emerging})
with those of ferromagnets (large spin polarization), which makes them promising candidates for next-generation spintronic devices.
Experimentally, altermagnetic order has been identified by angle-resolved photoemission spectroscopy in a growing number of materials, such as
CrSb~\cite{ding2024Large,reimers2024Direct,yang2025Threedimensional,zeng2024Observation}, MnTe~\cite{lee2024Broken,osumi2024Observation,krempasky2024Altermagnetic},
MnTe\textsubscript{2}~\cite{zhu2024Observation}, and KV\textsubscript{2}Se\textsubscript{2}O~\cite{jiang2025Metallica}, most of which are bulk crystals.

Nevertheless, the ongoing miniaturization and integration of spintronic devices give atomically thin two-dimensional~(2D) materials a clear advantage over their three-dimensional (3D) counterparts, and the theoretical design of 2D altermagnets has consequently become an active research frontier.
Several strategies have been proposed to break the combined $\mathcal{PT}$ (or $\bm{t}\mathcal{T}$) symmetry that protects spin
degeneracy~\cite{bai2024Altermagnetism,zeng2026Classificationa}, and thus to induce 2D altermagnetism; these include interlayer stacking (twisted-bilayer
NiCl\textsubscript{2}~\cite{zeng2024Bilayer} and SnS\textsubscript{2}/MnPSe\textsubscript{3}/SnS\textsubscript{2} heterostructures~\cite{sun2024Altermagnetism}), Janus structures
(Mn\textsubscript{2}PSe~\cite{liu2025Realizing} and Mn\textsubscript{2}SeTe~\cite{yu2024ChiralMagnons}), out-of-plane electric fields (CaMnSi~\cite{wang2025ElectricFieldInduced} and CrX\textsubscript{3} with X = Cl, Br, and
I~\cite{guo2025Externalfieldinduced}), and surface adsorption (VPS\textsubscript{3} and MnPSe\textsubscript{3}~\cite{liu2025Unlockinga}).
Despite these advances, intrinsic altermagnetic monolayers remain scarce, since the symmetry conditions required in two dimensions are more stringent than those in their bulk counterparts.
To date, only 63 theoretically predicted 2D altermagnetic monolayers have been cataloged~\cite{zeng2026Classificationa}, typical examples being
\textit{M}\textsubscript{2}Se\textsubscript{2}O~\cite{xu2026Chemical} (\textit{M} = V~\cite{ma2021Multifunctional}, Cr~\cite{cui2023Efficient},
Fe~\cite{wu2024ValleyRelated}, and Nb~\cite{xie2025Piezovalley}), CrO~\cite{guo2023Quantuma}, Ca(\textit{M}N)\textsubscript{2} (\textit{M} = Fe~\cite{cui2025Electric} and Co~\cite{zhang2024Predictable}), Fe\textsubscript{2}W\textit{Z}\textsubscript{4} (\textit{Z} = S, Se~\cite{tan2025Crystal}, and Te~\cite{tan2026Bipolarized}), pentagonal-lattice MnS\textsubscript{2} and CoPSe~\cite{wang2026Pentagonal}, and the metal--organic frameworks Cr(diz)\textsubscript{2}~\cite{che2025Inverse} and
Ru\textsubscript{2}(TCNQ)\textsubscript{2}~\cite{zhang2026Lifshitz}, where diz = 1,3-diazete and TCNQ = 7,7,8,8-tetracyanoquinodimethane.
Identifying additional intrinsic 2D altermagnetic monolayers is therefore a pressing task.

Fluorides have recently emerged as a promising class of materials for realizing 2D altermagnetism.
High-throughput calculations have identified several fluorides as intrinsic altermagnets, such as AgF\textsubscript{2}, VF\textsubscript{4}, RuF\textsubscript{4}, and TcF\textsubscript{4} monolayers~\cite{sodequist2024Twodimensional,wang2025ElectricFieldInduced}. Ferroelastic altermagnetism has moreover been realized under applied stress in ferroelastic VF\textsubscript{4}~\cite{zhang2021Twodimensionala} and RuF\textsubscript{4}~\cite{wang2022Magnetooptical} monolayers, thereby broadening the scope of multiferroic altermagnetism, 
and RuF\textsubscript{4} exhibits a pronounced magneto-optical Kerr effect arising from the breaking of $\mathcal{PT}$ symmetry~\cite{wang2022Magnetooptical}.
However, these works address individual compounds, and the wider family of 2D transition-metal tetrafluoride monolayers remains largely unexplored from an altermagnetic point of view.
In particular, the VF\textsubscript{4} and RuF\textsubscript{4} monolayers reported in Refs.~\cite{zhang2021Twodimensionala,wang2022Magnetooptical} adopt
structural prototypes that differ from the square-lattice $P\bar{4}2_1m$ phase considered here.
The present VF\textsubscript{4} polymorph is metastable, lying 56.56~meV/atom above the structure of Ref.~\cite{zhang2021Twodimensionala}, yet it is stable (see below), and metastable polymorphs are frequently accessible in experiments.

Inspired by these pioneering works, we combine CALYPSO structure searches with first-principles calculations to screen \textit{TM}F\textsubscript{4} monolayers (\textit{TM} = first-row transition metals) for intrinsic altermagnetism.
We identify the square-lattice VF\textsubscript{4}, CrF\textsubscript{4}, and
FeF\textsubscript{4} monolayers as a new family of intrinsic AMs and systematically evaluate their structural stability, electronic structure, and magnetic properties.
We further examine the effect of biaxial strain on their altermagnetic order and the possibility of an intrinsic piezoelectric response in these compounds.
These findings provide a symmetry-based design guideline for intrinsic altermagnetic monolayers and point to promising routes for spintronic applications.

\section{Computational Details}
To determine the lowest-energy structure of each 2D \textit{TM}F\textsubscript{4} composition, we employed the swarm-intelligence-based CALYPSO structure prediction method. CALYPSO~\cite{wang2010Crystal,wang2012CALYPSO,wang2012Effective,shao2022Symmetryorientated,gao2019Interface}
determines the ground-state crystal structure using the chemical composition as its sole input and has been successfully applied to predict the structures of various newly discovered magnets~\cite{chen2025Control,chen2025Prediction,gao2024Ultrahigh,han2024Ferromagnetism,wang2024Stoner}.
All first-principles calculations were performed in the framework of density functional theory (DFT) as implemented in the Vienna \textit{ab initio} simulation package (VASP)~\cite{kresse1996Efficient,kresse1996Efficiency}. The exchange--correlation energy was described by the Perdew--Burke--Ernzerhof
(PBE) functional within the generalized gradient approximation (GGA)~\cite{perdew1996Generalized}. Electron--ion interactions were treated with the projector augmented-wave
(PAW)~\cite{blochl1994Projector,kresse1999Ultrasoft} approach, and the PAW-PBE potentials recommended in the VASP library were adopted for the \textit{TM} and F atoms~\cite{paw_potentials}.
A vacuum layer of 15~\AA{} along the out-of-plane direction was introduced to suppress spurious interactions between periodic images.
The first Brillouin zone of the primitive cell was sampled with the Monkhorst--Pack scheme~\cite{monkhorst1976Special} using a $k$-point spacing of $0.03\times2\pi$~\AA$^{-1}$, together with a plane-wave energy cutoff of 520~eV; the same $k$-point density was retained in the supercell calculations.
All structures were fully relaxed with the conjugate-gradient algorithm until the residual Hellmann--Feynman force on each atom fell below 0.01~eV/\AA{}, and the electronic self-consistency was considered converged once the total-energy difference between two consecutive self-consistent-field iterations dropped below $10^{-6}$~eV.
To account for the strong on-site Coulomb repulsion among the $3d$ orbitals of the transition-metal ions, we adopted the GGA+$U$ scheme of Dudarev
\textit{et al.}~\cite{dudarev1998Electronenergyloss}, with effective Hubbard parameters $U_{\mathrm{eff}} = 3.1, 4.0, 4.0, 3.4, 7.7$, and 4.0~eV for V~\cite{jain2011Highthroughput}, Mn~\cite{wang2006Oxidation}, Fe~\cite{jain2011Formation}, Co~\cite{jain2011Highthroughput}, Ni~\cite{lindic2022FirstPrinciple}, and Cu~\cite{jain2011Highthroughput}, respectively.
For CrF\textsubscript{4}, the rotationally invariant GGA+$U$ formulation of Liechtenstein \textit{et al.}~\cite{liechtenstein1995Densityfunctional} was used instead, with a Hubbard correction ($U = 3.9$~eV and $J = 1.1$~eV) applied to the $3d$ electrons of Cr~\cite{guo2025Tunable}.
The phonon spectra were computed with the finite-displacement method as implemented in the PHONOPY code~\cite{togo2015First}, with the interatomic force constants derived from VASP calculations performed on $4\times4\times1$ (VF\textsubscript{4}) and $3\times3\times1$ (CrF\textsubscript{4} and FeF\textsubscript{4}) supercells.
In the raw phonon spectra, the out-of-plane flexural acoustic (ZA) mode exhibits small imaginary frequencies only in the vicinity 
of the $\Gamma$ point; these frequencies originate from the incomplete convergence of the long-range force constants with respect to the
supercell size, rather than from a genuine lattice instability. Since PHONOPY enforces only the translational sum rules, the second-order force constants were subsequently refitted 
with the hiPhive package~\cite{eriksson2019Hiphive}, which additionally imposes the Born--Huang rotational invariance and the Huang equilibrium
conditions~\cite{born1954Dynamical,lin2022GeneralInvariance}, thereby removing the residual artifacts in the lowest transverse-acoustic branch.
The refits were carried out with cluster cutoffs of 8.5, 6.7, and 7.1~\AA{} for VF\textsubscript{4}, CrF\textsubscript{4}, and FeF\textsubscript{4}, respectively.

To evaluate the thermal stability of the \textit{M}F\textsubscript{4} monolayers, \textit{ab initio} molecular dynamics (AIMD) simulations were carried out at 300~K in the NVT ensemble with VASP, using a $3\times3\times1$ supercell, a 2~fs time step, and a total simulation time of 6~ps.
The temperature was maintained by a Nos\'e--Hoover thermostat~\cite{nose1984Unified,hoover1985Canonical}.
The piezoelectric stress coefficients $e_{ij}$ were computed within density functional perturbation theory~\cite{gonze1997Dynamical}.
The 3D piezoelectric tensors are converted to their 2D (area-normalized) forms according to $e_{ij} ^{2\mathrm{D}}= L_z e_{ij} ^{3\mathrm{D}}$, where $L_z$ is the height of the unit cell along \textit{z}, including the vacuum layer.
The N\'eel temperature ($T_{\mathrm{N}}$) of the CrF\textsubscript{4} monolayer was estimated from heat-bath Monte Carlo (MC) simulations performed with the Uppsala
Atomistic Spin Dynamics (UppASD) program~\cite{skubic2008Method} on a $100\times100$ square spin lattice with periodic boundary conditions.
At each temperature, the first $10^{6}$ MC sweeps were discarded for thermalization and the following $10^{6}$ sweeps were used for statistical averaging.

\section{Results and analysis}
\subsection{Screening intrinsic altermagnets}
Systematic DFT calculations and symmetry analysis reveal that square-lattice \textit{M}F\textsubscript{4} (\textit{M} = V, Cr, Fe) monolayers, which adopt a previously unexplored crystal structure, are a new family of intrinsic AMs, as characterized by spin splitting in their band structures.
The screening process consists of four key steps, which is illustrated in \cref{fig1}:
\begin{figure}[htbp]
	\centering
	\includegraphics[width=0.79\linewidth]{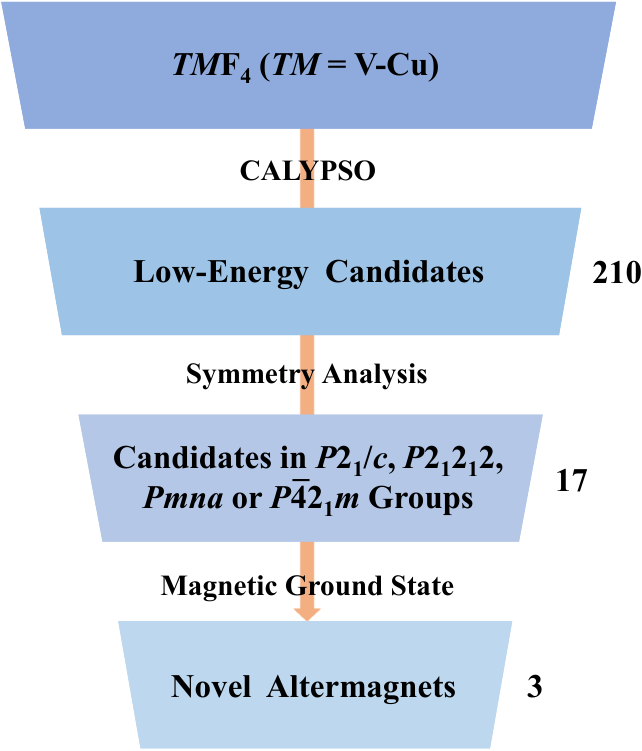}
	\caption
	{Screening scheme of 2D \textit{M}F\textsubscript{4} AMs.}
	\label{fig1}
\end{figure}

\Cref{fig1} is explained as follows:

1) Altermagnets exhibit spin splitting without SOC.
We therefore use nonrelativistic spin splitting as the primary screening criterion and focus on light compounds comprising 3\textit{d} transition metal elements, for which this criterion is most directly applicable.
The unpaired electrons in 3\textit{d} orbitals usually induce magnetism in transition metal compounds. 
For the chemical formula \textit{TM}F\textsubscript{4}, the \textit{TM} atoms lose about four electrons and form \textit{TM}\textsuperscript{4+} ions.
The viable \textit{TM} elements are therefore V, Cr, Mn, Fe, Co, Ni, and Cu, since their \textit{TM}$^{4+}$ ions are expected to retain unpaired electrons.

2) To achieve the zero-net-magnetization characteristic of AMs, the \textit{TM}F\textsubscript{4} unit cell is designed to contain only two magnetic atoms.
The low-energy structure of \textit{TM}F\textsubscript{4} monolayer is predicted using the CALYPSO method combined with non-magnetic calculations of VASP.
Our structure searches find a total of 210 low-energy monolayer structures of \textit{TM}F\textsubscript{4}.
 
3) We then use amcheck~\cite{smolyanyuk2024Tool,smolyanyuk2024Codebase} to analyze the symmetry of the low-energy candidates obtained above.
For the candidates to be AMs, the combined symmetry operations of translation, inversion and a spin-flip do not map a spin-up magnetic atom onto a spin-down atom.
However, other symmetry operations can give rise to such mappings~\cite{smejkal2022EmergingResearch,hussain2025Exploring}.
The results suggest that 17 materials belonging to specific space groups may exhibit altermagnetism.

4) After excluding previously reported structural prototypes, we screen the remaining candidates for potential AMs via first-principles calculations.
If the N\'eel order is the magnetic ground state and the electronic structure exhibits spin-splitting, the candidate is identified as a potential altermagnetic material~\cite{naka2025Altermagnetic}.
\begin{figure}[htbp]
	\centering
	\includegraphics[width=1\linewidth]{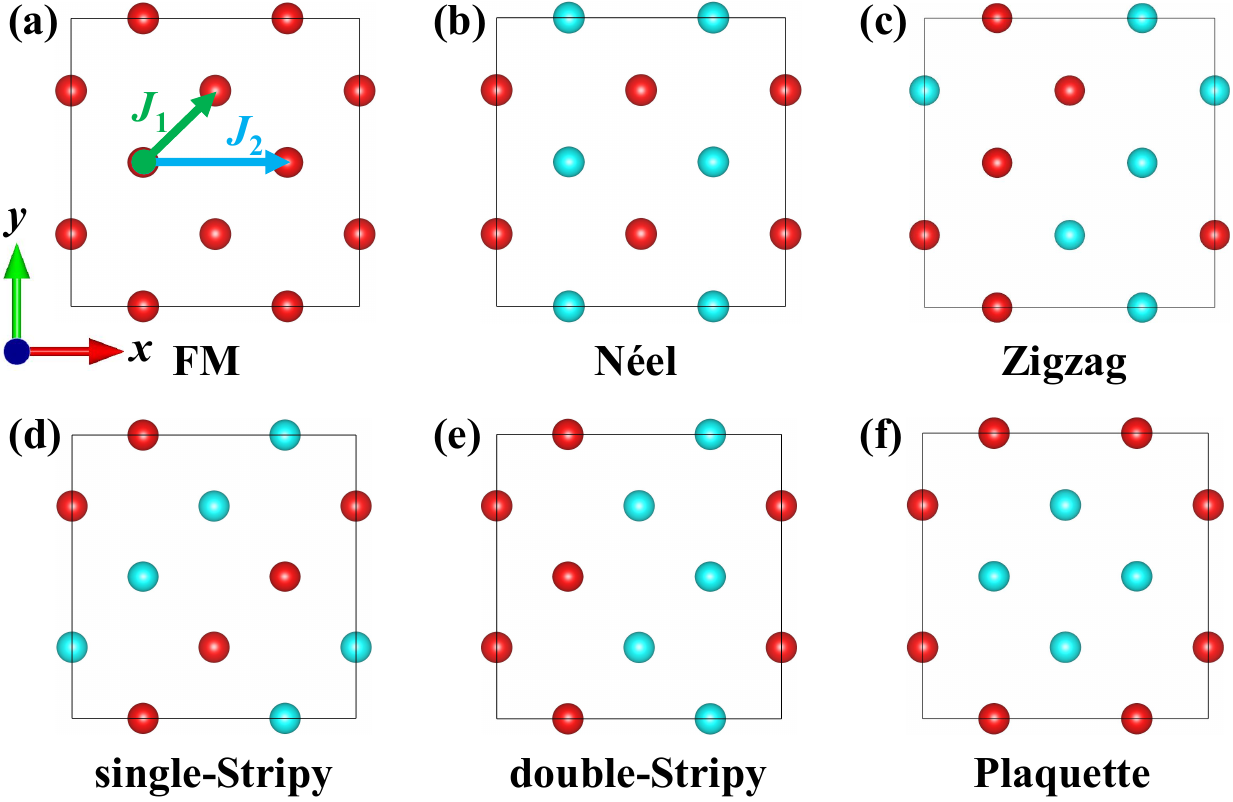}
	\caption
	{Six possible magnetic configurations of \textit{M}F\textsubscript{4} monolayers: (a) FM, (b) N\'eel-type AFM, (c) zigzag AFM, (d) single-stripy AFM, (e) double-stripy AFM, and (f) plaquette AFM states, where the red and blue balls correspond to the spin-up and spin-down states of the \textit{M} atoms, respectively. 
	The nearest-neighbor $J_1$ and next-nearest-neighbor $J_2$ exchange interactions in the \textit{M}F\textsubscript{4} monolayers are labeled with green and blue arrows.}
	\label{fig2}
\end{figure}

The magnetic ground state of monolayer \textit{TM}F\textsubscript{4} is examined by comparing the total energies of several possible spin configurations in a large supercell ($2\times 2\times 1$) [see \cref{fig2}]. 
As listed in \cref{table1}, the N\'eel-type AFM configuration is the most energetically favorable state for VF\textsubscript{4}, CrF\textsubscript{4}, and FeF\textsubscript{4}, indicating that all three  tetrafluorides adopt a N\'eel-type AFM ground state. 
Meanwhile, the FM order is the ground state in MnF\textsubscript{4}, the plaquette AFM order is the most stable in CoF\textsubscript{4} and NiF\textsubscript{4}, and the single-stripy AFM order is the most stable in CuF\textsubscript{4}. 
Overall, these findings suggest that \textit{M}F\textsubscript{4} (\textit{M} = V, Cr, Fe) monolayers with a previously unreported structure emerge as promising candidates for altermagnetic behavior.
\Cref{fig4}\sref{fig4}{b} presents the N\'eel-type AFM configuration of the \textit{M}F\textsubscript{4} monolayer, where magnetic \textit{M}\textsuperscript{A} and \textit{M}\textsuperscript{B} sublattices carry antiparallel spin alignment. 

\begin{figure}[htbp]
\centering
\includegraphics[width=1\linewidth]{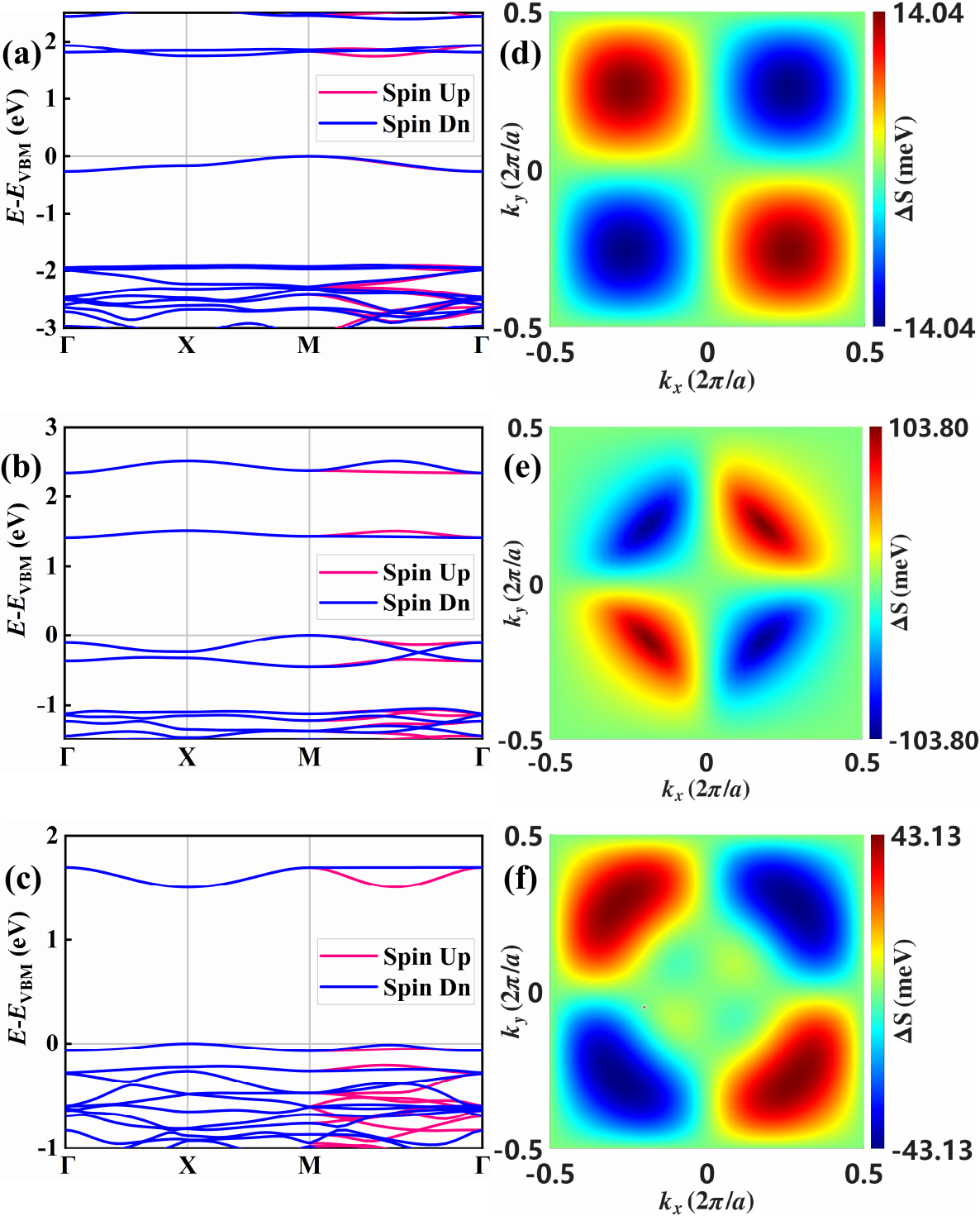}
\caption
{Spin-resolved electronic band structures of (a) VF\(_4\), (b) CrF\(_4\), and (c) FeF\(_4\) monolayers in the absence of SOC, where red (blue) solid lines denote the spin-up (spin-down) states.
(d-f) Corresponding momentum-resolved spin splitting between the two uppermost valence bands over the entire first Brillouin zone. The momentum \(k\) is in units of $2\pi/a$, with \textit{a} the lattice constant of the \textit{M}F\(_4\) monolayers.}
\label{fig3}
\end{figure}

\begin{table}[htbp]
	\centering
	\caption{Calculated relative energies (in units of meV per formula unit (f.u.)) of \textit{M}F\textsubscript{4} monolayers with six possible spin configurations.
	For each compound, the energies are referenced to its ground state, i.e., the N\'eel order for VF\(_4\), CrF\(_4\), and FeF\(_4\), the FM order for MnF\(_4\), the plaquette order for CoF\(_4\) 
	and NiF\(_4\), and the single-stripy order for CuF\(_4\).
    }
	\vspace*{5pt}
	\label{table1}
	\renewcommand{\arraystretch}{1.5} 
    \setlength{\abovecaptionskip}{10pt}
	\setlength{\heavyrulewidth}{1.5pt}
	\setlength{\lightrulewidth}{0.8pt}
	\begin{tabular} {L{1.4cm} M{0.9cm} M{0.9cm} M{0.8cm} M{0.8cm} M{0.7cm} M{1.1cm} M{0.9cm}}
	\toprule
	&   $\mathbf{VF_4}$&   $\mathbf{CrF_4}$&   $\mathrm{MnF}_4$&  $\mathbf{FeF_4}$&  
	      $\mathrm{CoF}_4$&  $\mathrm{NiF}_4$&   $\mathrm{CuF}_4$   \\
	\midrule  
	\textbf{FM} &              3.41&   7.34&   0.00&   5.56&   0.86&   50.09&    303.16   \\
	\textbf{N\'eel}&           0.00&   0.00&   3.77&   0.00&   0.52&   183.86&   320.12   \\
	\textbf{Zigzag}&           1.66&   3.87&   1.67&   2.09&   0.47&   479.41&   212.10   \\
	\textbf{single-stripy} &   \midnum{1.84}&   \midnum{3.96}&   \midnum{1.62}&   \midnum{2.10}&   \midnum{0.88}&   \midnum{92.59}&    \midnum{0.00}     \\
	\textbf{double-stripy} &   \midnum{1.43}&   \midnum{3.79}&   \midnum{1.83}&   \midnum{2.35}&   \midnum{0.06}&   \midnum{419.08}&   \midnum{333.28}   \\
	\textbf{plaquette}&        1.44&   3.79&   1.78&   2.35&   0.00&   0.00&     288.50   \\
	\bottomrule
	\end{tabular} 
\end{table}
As depicted in \cref{fig3}\sref{fig3}{a-c}, the spin-polarized band structures without~SOC reveal that monolayer VF\textsubscript{4}, CrF\textsubscript{4}, and FeF\textsubscript{4} exhibit sizeable band gaps of approximately 1.75, 1.41, and 1.51 eV, respectively. 
Both VF\textsubscript{4} and CrF\textsubscript{4} are indirect-bandgap semiconductors, whereas FeF\textsubscript{4} presents a direct bandgap with conduction band minimum and valence band maximum located at the X point. 
For the \(M\)F\textsubscript{4} monolayers, the spin-up and spin-down states are degenerate along $\Gamma$--X--M, whereas a sizable momentum-dependent spin splitting emerges along the $\Gamma$--M path.
This is the $d$-wave spin texture of the N\'eel-ordered $D_{2d}$ layer, spin splitting $\Delta S(\bm{k})\propto \sin k_{x}a\,\sin k_{y}a$, whose nodal lines coincide with the $\Gamma$--X and X--M paths.
These results confirm that the \textit{M}F$_4$ monolayers (\textit{M} = V, Cr, Fe) indeed exhibit intrinsic altermagnetic properties.

\subsection{Structure and stability}
\begin{figure}[htbp]
    \centering
    \includegraphics[width=1\linewidth]{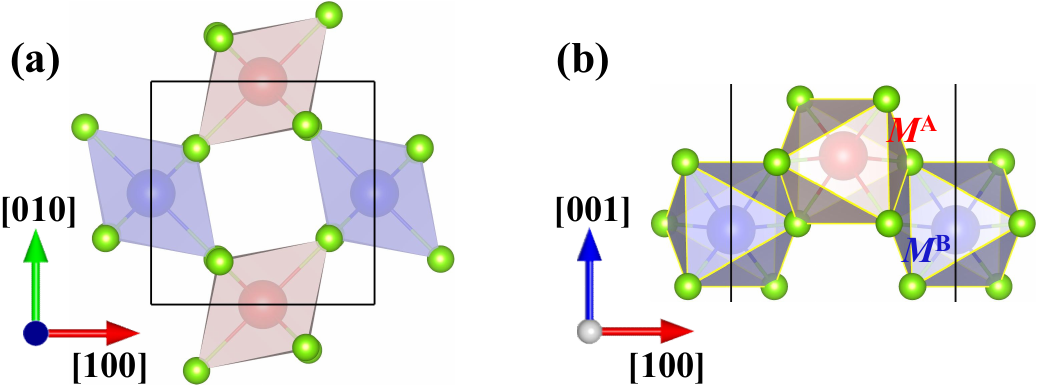}
    \caption
    {(a) Top and (b) front views of the \textit{M}F\textsubscript{4} monolayers.
    Red and blue spheres denote \textit{M} atoms belonging to the two opposite-spin sublattices (\textit{M}\textsuperscript{A} and \textit{M}\textsuperscript{B}), respectively, while green spheres denote F atoms.
    The black square marks the primitive cell.}
    \label{fig4} 
\end{figure}

The optimized \textit{M}F\textsubscript{4} monolayers [\cref{fig4}] belong to the tetragonal space group $P\bar{4}2_{1}m$ (No. 113) with the $D_{2d}$ point group.
The primitive cell contains two transition-metal (\textit{M} = V, Cr, Fe) atoms and eight F atoms, corresponding to two formula units.
The optimized lattice constants are $a= b=4.698$, 4.691, and 4.814~\AA{} for VF\textsubscript{4}, CrF\textsubscript{4}, and FeF\textsubscript{4}, respectively (\cref{table3}).
As shown in \cref{fig4}\sref{fig4}{b}, each \textit{M} atom is coordinated by six F atoms that form a distorted \textit{M}F\textsubscript{6} octahedron.
Two of the six F vertices belong exclusively to that octahedron, whereas each of the remaining four is shared by two adjacent octahedra, which gives rise to a buckling along the $x$ direction.
The lattice comprises two symmetrically distinct \textit{M}F\textsubscript{6} octahedra, which define the opposite-spin sublattices \textit{M}\textsuperscript{A} and \textit{M}\textsuperscript{B}.

\begin{figure*}[htbp]
	\centering
	\includegraphics[width=0.93\linewidth]{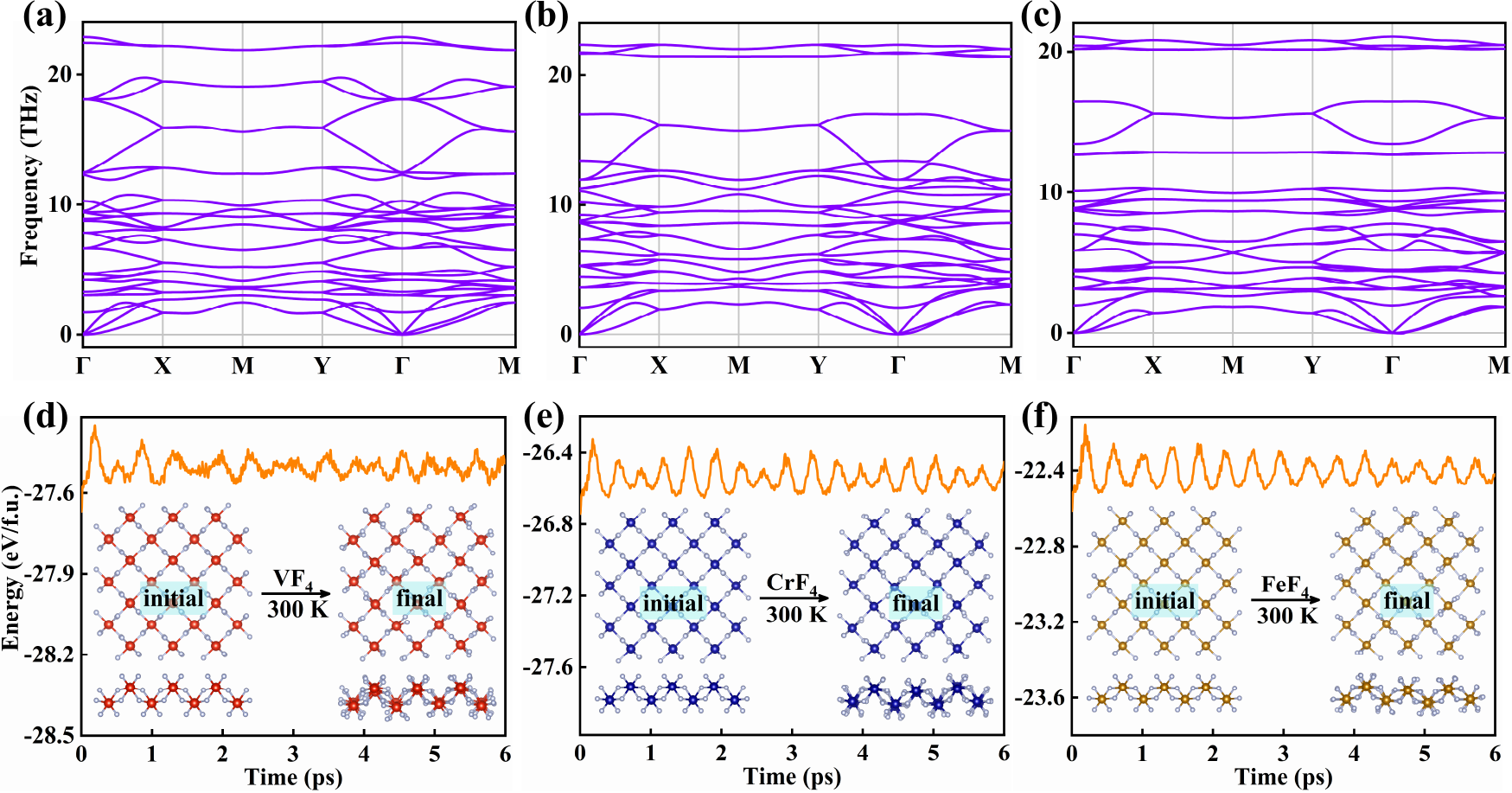}
	\caption
	{Calculated phonon spectra of the (a) VF\textsubscript{4}, (b) CrF\textsubscript{4}, and (c) FeF\textsubscript{4} monolayers.
	Total energy versus simulation time for the (d) VF\textsubscript{4}, (e) CrF\textsubscript{4}, and (f) FeF\textsubscript{4} monolayers during the AIMD simulations.
	Insets: snapshots of the atomic structure at 0 and 6~ps.}
\label{fig5}
\end{figure*}

To assess the feasibility of experimentally synthesizing \textit{M}F\textsubscript{4} monolayers, we calculate the formation energy per atom as $E_{\mathrm{f}}=(E_{M\mathrm{F}_4}-2\mu_M-8\mu_{\mathrm{F}})/10$, where $E_{M\mathrm{F}_4}$ is the total energy of the primitive cell and $\mu_M$ and $\mu_{\mathrm{F}}$ are the per-atom chemical potentials of the constituents in their most stable elemental phases, $\mu_M= E_M ^\mathrm{bcc}/2$ (2 atoms in the bulk bcc cell) and $\mu_{\mathrm{F}}=E(\mathrm{F}_{2})/2$.
The calculated $E_{\mathrm{f}}$ values are about $-2.93$~eV/atom for VF\textsubscript{4}, $-2.45$~eV/atom for CrF\textsubscript{4}, and $-2.04$~eV/atom for FeF\textsubscript{4}, all lower than those of MoF\textsubscript{3} ($-1.67$~eV/atom)~\cite{zhou2024Two} and Cr$_2$I$_3$F$_3$ ($-1.31$~eV/atom)~\cite{niu2022LargeVertical} monolayers.
The negative values indicate exothermic formation reactions, which, together with the dynamical and thermal stabilities established below, suggests that the \textit{M}F\textsubscript{4} monolayers are promising candidates for experimental synthesis.
The phonon spectra of the \textit{M}F\textsubscript{4} monolayers are presented in \cref{fig5}\sref{fig5}{a-c}.
After the force constants were refitted with hiPhive, no imaginary frequencies appear anywhere in the Brillouin zone, confirming the dynamical stability of all three monolayers.
In addition, as illustrated in \cref{fig5}\sref{fig5}{d-f}, the total energy of each monolayer oscillates only slightly around a constant value throughout the 6~ps AIMD simulation at 300~K.
The atomic structures remain intact, without reconstruction, at the end of the simulation, indicating thermal stability.
The $P\bar{4}2_{1}m$ phases of CrF\textsubscript{4} and FeF\textsubscript{4} predicted here are lower in energy than the corresponding $P4/mmm$ structures of Ref.~\cite{yorulmaz2026Stability}
by 94.2 and 2.3~meV/f.u., respectively, indicating that $P\bar{4}2_{1}m$ is energetically favored over $P4/mmm$ for both monolayers.

\subsection{Magnetic and electronic properties}
\begin{figure*}[htbp]
	\centering
	\includegraphics[width=0.9\linewidth]{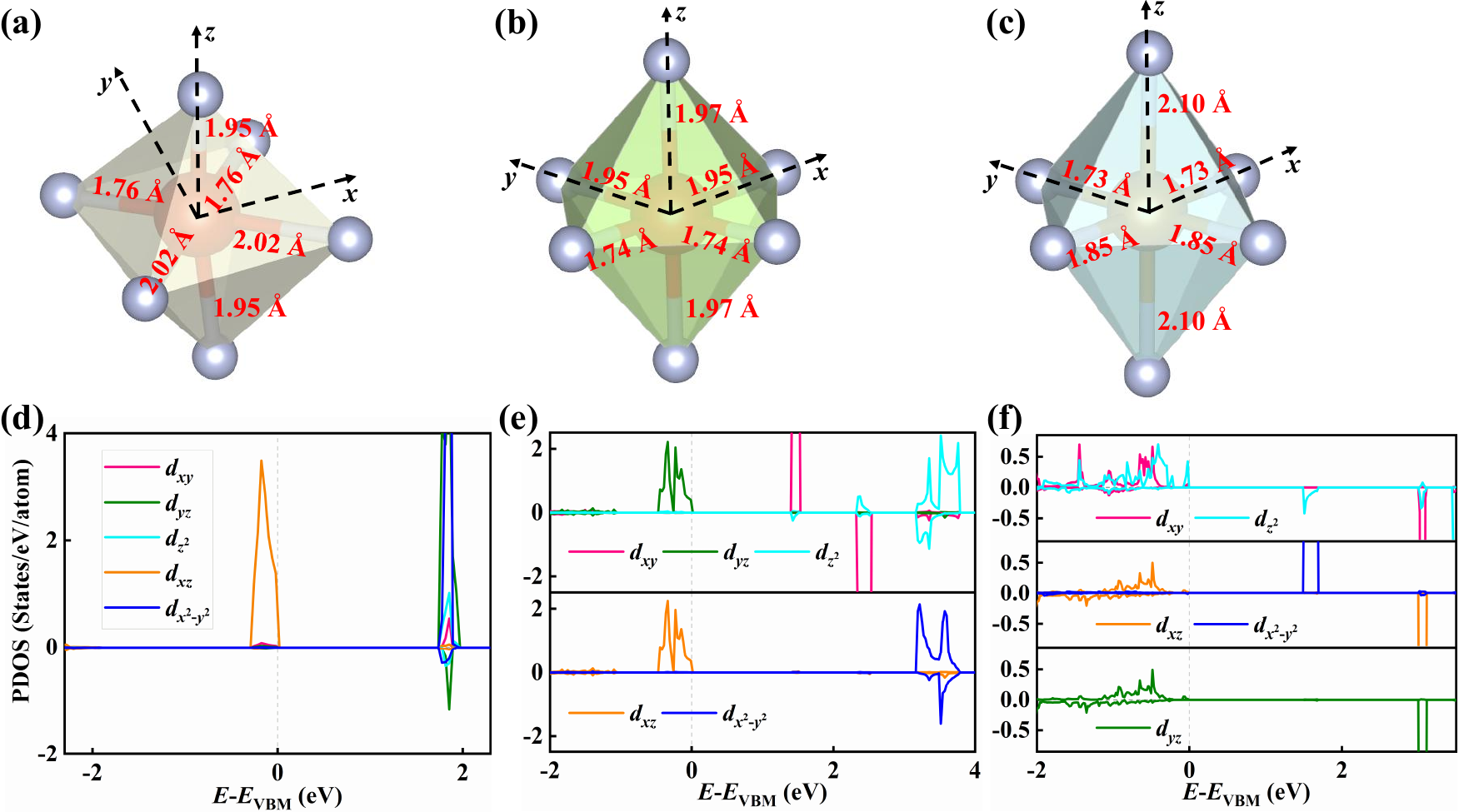}
	\caption
	{The local octahedral coordinate system of (a) VF\textsubscript{6}, (b) CrF\textsubscript{6}, and (c) FeF\textsubscript{6} clusters, along with the corresponding \textit{M}--F bond lengths. 
	The site-projected DOS of the $3d$ orbitals for the (d) V1, (e) Cr1, and (f) Fe1 ions in the \textit{M}F\textsubscript{4} monolayers under the local octahedral crystal field.}
    \label{fig6} 
\end{figure*}
\begin{table}[htbp]
	\centering
	\caption{Energies (meV per unit cell) of the \textit{M}F\textsubscript{4} monolayers for magnetization along the \textit{x}, \textit{y}, and \textit{z} directions, relative to the easy axis of each compound; the sign convention of the MAE is defined in the main text.}
	\vspace*{5pt}
	\label{table2}
	\renewcommand{\arraystretch}{1.5} 
	\setlength{\heavyrulewidth}{1.2pt}
	\setlength{\lightrulewidth}{0.6pt}
	\begin{tabular} {M{1.6cm}  M{1.5cm} M{1.5cm} M{1.5cm}}
		\toprule
		\textbf{Direction}&  \textbf{\textit{x}}&  \textbf{\textit{y}}&  \textbf{\textit{z}} \\
		\midrule
		$\mathbf{VF_4}$ &   0.006&  0.00&  0.13  \\
		$\mathbf{CrF_4}$&   0.52&   0.54&  0.00  \\
		$\mathbf{FeF_4}$&   0.00&   0.00&  1.06  \\
		\bottomrule
	\end{tabular} 
\end{table}
According to the Mermin--Wagner theorem~\cite{mermin1966Absence}, thermal fluctuations destroy long-range magnetic order in an ideal 2D isotropic Heisenberg model at any finite temperature.
However, magnetocrystalline anisotropy~\cite{huang2017LayerdependentFerromagnetism} lifts this restriction by breaking the continuous spin-rotational symmetry, which is crucial for stabilizing long-range magnetic order in 2D systems.
The magnetic anisotropy energy (MAE) is obtained from GGA+$U$ calculations including SOC.
We compare the total energies corresponding to magnetization along the \textit{x}, \textit{y}, and \textit{z} directions, with the results summarized in \cref{table2}.
In \cref{table2}, the energies are referenced to the easy axis of each compound, and the MAE quoted in the text is defined as $E_y-E_z$.
Positive and negative MAE values therefore indicate an out-of-plane and an in-plane easy magnetization axis, respectively. 
For the VF\textsubscript{4} monolayer, the MAE amounts to $-0.13$~meV/cell, revealing that the spins preferentially align along the in-plane \textit{y} axis.
This value is larger in magnitude than those of some 2D altermagnets, such as V\textsubscript{2}STeO ($-0.081$~meV/cell)~\cite{chang2025ValleyRelated} and Fe\textsubscript{2}MoSe\textsubscript{4} (0.107~meV/cell)~\cite{fan2025Valleydependent} monolayers.
CrF\textsubscript{4} exhibits a pronounced out-of-plane MAE of 0.54~meV/cell, with the easy axis along the \textit{z} direction.
This value exceeds those reported for other 2D altermagnets, e.g., Fe$_2$MoS$_2$Se$_2$ (0.498~meV/cell)~\cite{guo2024Valley}, Cr\textsubscript{2}O ($-0.31$~meV/cell)~\cite{zhang2025Giant}, and Mg(FeN)\textsubscript{2} ($-0.297$~meV/cell)~\cite{wang2025Achieving}.
The FeF\textsubscript{4} monolayer shows easy-plane magnetic anisotropy, as evidenced by the calculated MAE of $-1.06$~meV/cell, whose magnitude is larger than those of CuF\textsubscript{2} (0.6~meV/cell)~\cite{peng2025Ferroelastic}, Mn\textsubscript{2}Se\textsubscript{2}O ($-0.612$~meV/cell)~\cite{huang2024Emerging}, and Nb\textsubscript{2}SeTeO ($-0.697$~meV/cell)~\cite{xie2025Piezovalley} monolayers.

When SOC is included with the magnetization aligned along the easy axis, the band dispersion shows only negligible modifications, confirming that the altermagnetic character originates primarily from nonrelativistic exchange interactions. 
Thus, SOC can be safely neglected in the subsequent band-structure analyses.
We further calculate the momentum-resolved nonrelativistic spin splitting energy [\cref{fig3}\sref{fig3}{d-f}], defined as $\Delta S(\bm{k})=E_{\uparrow}(\bm{k})-E_{\downarrow}(\bm{k})$, throughout the full Brillouin zone for the two highest valence bands of the \textit{M}F\textsubscript{4} monolayers.
This confirms the characteristic momentum-dependent spin polarization at generic $\bm{k}$ points, which distinguishes these altermagnets from conventional antiferromagnets.
The maximum spin splitting along the $\Gamma$--M path reaches 14.04, 103.80, and 43.13~meV for the VF\(_4\), CrF\(_4\), and FeF\(_4\) monolayers, respectively.
Notably, the spin splitting of CrF\textsubscript{4} is comparable to those of previously reported 2D altermagnets, such as CuF\textsubscript{2} (98~meV)~\cite{peng2025Ferroelastic}, MnS\textsubscript{2} (109~meV)~\cite{wang2026Pentagonal}, Ti\textsubscript{2}S\textsubscript{2}O (90.54~meV)~\cite{zou2025Monolayer}, and VF\textsubscript{4} (50~meV)~\cite{sodequist2024Twodimensional} monolayers.
The splitting of our VF\textsubscript{4} phase (14.04~meV) is smaller than the 50~meV reported for the previous VF\textsubscript{4} prototype, owing to the different structures and orbital occupations.
These results establish the \textit{M}F\textsubscript{4} (\textit{M} = V, Cr, Fe) monolayers as intrinsic altermagnets.

\begin{figure*}[htbp]
	\centering
	\includegraphics[width=0.8\linewidth]{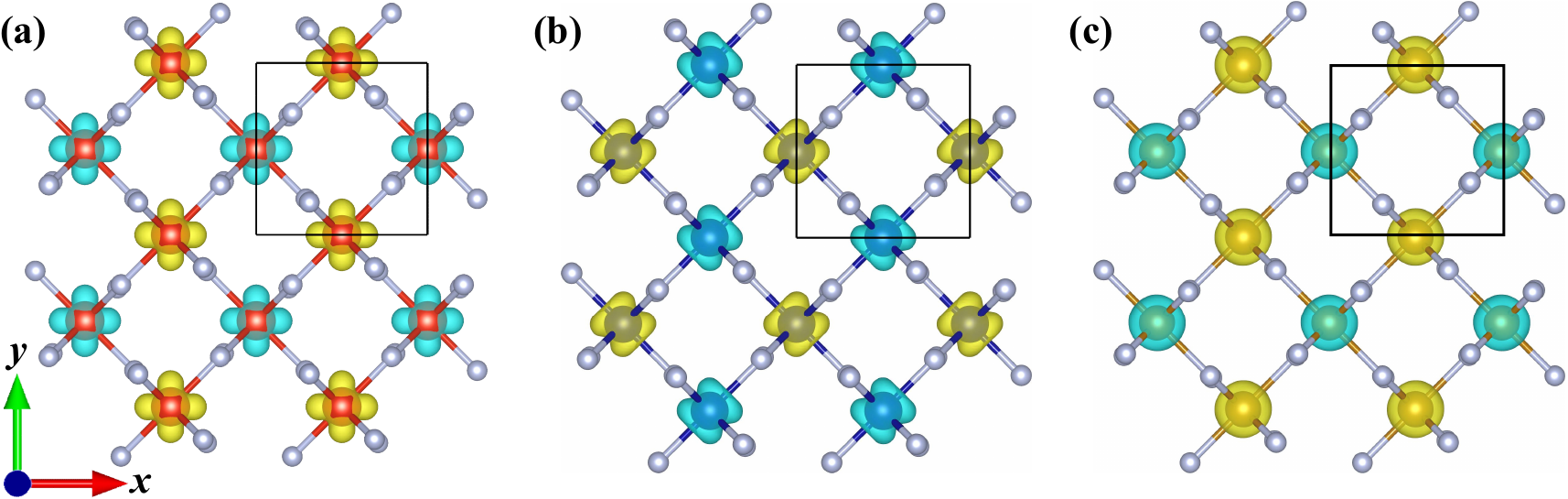}
	\caption
	{Three-dimensional real-space spin density distributions of (a) VF\textsubscript{4}, (b) CrF\textsubscript{4}, and (c) FeF\textsubscript{4} monolayers in the N\'eel-type AFM ground state, where yellow and cyan isosurfaces represent the spin-up and spin-down components, respectively. 
    The isosurface values are 0.02, 0.03, and 0.06 electrons/\AA{}$^{3}$ for (a--c), respectively.}
    \label{fig7}
\end{figure*}

In crystal field theory, the fivefold-degenerate $d$ orbitals in a perfect octahedral environment first split into two groups: the low-lying threefold-degenerate $t_{2g}$ orbitals and the higher-energy twofold-degenerate $e_{g}$ orbitals. 
As displayed in \cref{fig6}\sref{fig6}{a-c}, the two axial \textit{M}--F bonds are equal in length, whereas the four equatorial ones are unequal.
This distortion of the \textit{M}F\textsubscript{6} octahedron lowers the local symmetry and splits the $d$ orbitals into five nondegenerate levels.
In VF\textsubscript{4}, bonding with the neighboring F atoms removes approximately four electrons from each V atom, forming a V\textsuperscript{4+} ion with [Ar] $3d^{1}$ electron configuration. 
The orbital-resolved density of states (DOS) of the V1 ion [\cref{fig6}\sref{fig6}{d}] shows that only the spin-up $d_{xz}$ orbital is occupied below the Fermi level \(E_{F}\), with all the other $d$ orbitals unoccupied---consistent with one unpaired electron per V\textsuperscript{4+} ion ($S=1/2$).
This occupation gives a local magnetic moment of approximately 1~$\mu_{\mathrm{B}}$ per V atom.
Similarly, the DOS of the Cr1 ion, which has two $3d$ electrons, shows that the spin-up $d_{xz}$ and $d_{yz}$ orbitals lie below \(E_{F}\) [\cref{fig6}\sref{fig6}{e}], while the remaining orbitals lie above it, in accordance with the Pauli exclusion principle and Hund's rule.
Hence, the two $3d$ electrons form a high-spin state, i.e., a spin-triplet configuration ($S=1$), resulting in a local magnetic moment of approximately 2~$\mu_{\mathrm{B}}$.
For Fe\textsuperscript{4+} with four $3d$ electrons, the DOS of the Fe1 ion [see \cref{fig6}\sref{fig6}{f}] shows that three spin-up electrons fill the three $t_{2g}$ orbitals and the fourth occupies the $d_{z^2}$ orbital, leaving the remaining $d$ orbitals unoccupied.
This leads to a high-spin state with $S=2$ and a local magnetic moment of about 4~$\mu_{\mathrm{B}}$ per Fe ion. 
\Cref{fig7} shows the real-space spin densities in the N\'eel-type AFM state, defined as $\rho_s(\vec{r})=\rho_{\uparrow}(\vec{r})-\rho_{\downarrow}(\vec{r})$, where $\rho_{\uparrow}(\vec{r})$ and $\rho_{\downarrow}(\vec{r})$ denote the spatial distributions of the spin-up and spin-down charge densities, respectively.
The local magnetization originates primarily from the \textit{M} sites, with calculated magnetic moments of $\sim0.97$~$\mu_{\mathrm{B}}$/V, $\sim1.92$~$\mu_{\mathrm{B}}$/Cr, and $\sim3.59$~$\mu_{\mathrm{B}}$/Fe, consistent with the crystal-field analysis above.

\begin{table}[htbp]
	\centering
	\caption{Lattice constant ($a$, in \AA{}), magnetic moments ($M$, in $\mu_{\mathrm{B}}$/atom), the magnitude of the classical spin vector $|\vec S|$ carried by the \textit{M}-$3d$ electrons, and the Heisenberg exchange parameters mapped from DFT calculations ($J$, in meV) for the \textit{M}F\textsubscript{4} monolayers.
	} 
	\vspace*{5pt}
	\label{table3}
	\renewcommand{\arraystretch}{1.5} 
	\setlength{\heavyrulewidth}{1.2pt}
	\setlength{\lightrulewidth}{0.6pt}
	\begin{tabular} {M{1.2cm} M{1.8cm} M{1.8cm} M{2.2cm}}
		\toprule
		&  $\mathbf{VF}_4$&   $\mathbf{CrF}_4$&  $\mathbf{FeF}_4$  \\
		\midrule
		$a$&       4.698&    4.691&    4.814      \\
		$M$&       0.97&    1.92&     3.59        \\
		$|\vec S|$&  $\frac{1}{2}$&   1&    2     \\
		$J_1$&     $-3.41$&   $-1.84$&    $-0.35$       \\
		$J_2$&     $-0.56$&   0.058&    $-0.054$      \\
		\bottomrule
	\end{tabular} 
\end{table}

\begin{figure}[htbp]
    \centering
    \includegraphics[width=0.88\linewidth]{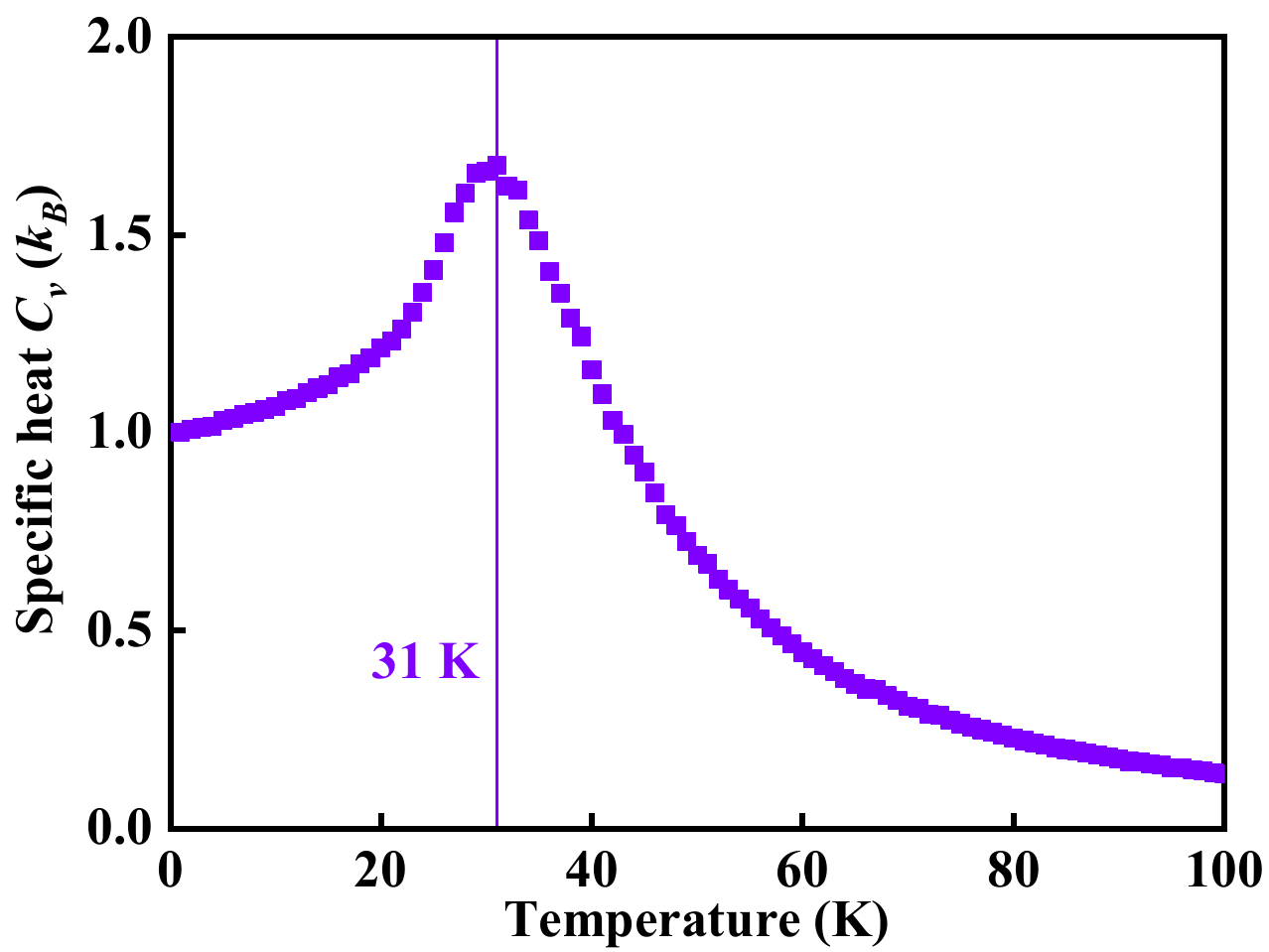}
    \caption
    {Temperature dependence of the specific heat $C_v$ of the CrF\(_4\) monolayer, obtained from Monte Carlo simulations after equilibration at each temperature.}
    \label{fig8}
\end{figure}

The magnetic phase transitions of the three altermagnets are then examined by classical Monte Carlo simulations based on the anisotropic Heisenberg Hamiltonian~\cite{evans2014Atomistic}:
\begin{equation}
\mathcal{H}= -J_1\sum_{\langle i,j \rangle} \vec S_i \cdot \vec S_j 
-J_2\sum_{\langle\langle i,j \rangle\rangle} \vec S_i\cdot\vec S_j
-A \sum_{i} \,(S_i ^z)^{2}.\label{eq:Hsp}
\end{equation}
Here, $\vec S_i$ is the classical spin vector of the \textit{M} atom at site $i$, and $J_1$ and $J_2$ are the nearest-neighbor and next-nearest-neighbor exchange interactions, respectively, as illustrated in \cref{fig2}\sref{fig2}{a}.
The last term in Eq.~\eqref{eq:Hsp} is the single-ion anisotropy, where $z$ is the easy axis for $A>0$ and the hard axis for $A<0$ (the $xy$ plane is then an easy plane).
This assignment is consistent with the easy magnetization directions determined above (\cref{table2}).
The corresponding anisotropy constant is $A=\mathrm{MAE}/(2|\vec S|^2)$, where MAE is taken per unit cell and the factor of two arises from the two \textit{M} ions per cell.
Evaluating this expression gives $A\approx -0.26$, 0.27, and $-0.13$~meV per \textit{M} ion for VF\(_4\), CrF\(_4\), and FeF\(_4\), respectively.
In a strictly 2D system, such an anisotropy is necessary for long-range magnetic order at finite temperature, in accordance with the Mermin--Wagner theorem.
The transition is Ising-like for CrF\(_4\), which has an out-of-plane easy axis, and XY-like for VF\(_4\) and FeF\(_4\), whose in-plane anisotropy is much weaker (see \cref{table2}).
Since $(S_i ^z)^2$ takes the same value for $\vec S_i$ and $-\vec S_i$, the anisotropy contributes equally to the energy of the two antiparallel sublattices and does not disturb the collinear N\'eel order or the symmetry protecting the altermagnetic spin splitting.
Through the energy mapping method, the exchange coupling strengths $J_1$ and $J_2$ can be extracted from the total energy differences (see \cref{table1}) of three spin configurations: FM, N\'eel-type AFM (nAFM), and double-stripy AFM (dAFM) [Figs. \ref{fig2}\sref{fig2}{a}, \ref{fig2}\sref{fig2}{b}, and \ref{fig2}\sref{fig2}{e}].
The $2\times2\times1$ supercell used in the mapping contains eight \textit{M} spins with 16 nearest-neighbor and 16 next-nearest-neighbor \textit{M}--\textit{M} bonds, so the per-f.u. energies in \cref{table1} must be multiplied by eight to obtain the supercell energies used below.
The energies of the three magnetic phases can be described as: 

\begin{subequations}  \label{eq:energy_group}
\begin{align}
	E_{\text{FM}} &= E_0 -16J_1 |\vec S|^2 -16J_2 |\vec S|^2;\label{eq:fm}  \\
	E_{\text{nAFM}} &= E_0 +16J_1 |\vec S|^2 -16J_2 |\vec S|^2;\label{eq:nafm} \\
	E_{\text{dAFM}} &= E_0;\label{eq:dafm}
\end{align}
\end{subequations}
where $E_0$ accounts for the spin-independent background energy together with the single-ion anisotropy term, serving as a fitting constant.
Solving Eqs.~\eqref{eq:fm}--\eqref{eq:dafm} yields the $J_1$ and $J_2$ values summarized in \cref{table3}.
Positive and negative $J$ correspond to parallel and antiparallel alignment of neighboring spins, i.e., ferromagnetic and antiferromagnetic coupling, respectively. 
The V--F--V, Cr--F--Cr, and Fe--F--Fe bond angles are approximately $142.7^\circ$, $137.7^\circ$, and $138.0^\circ$, respectively.
According to the Goodenough--Kanamori--Anderson rules~\cite{goodenough1955Theory,kanamori1959Superexchange,anderson1950Antiferromagnetism}, the superexchange interaction between nearest-neighbor magnetic ions, mediated by the bridging F anions, favors antiparallel spin alignment, which accounts for the antiferromagnetic nature of $J_1$.
Note that $|J_1|$ is significantly larger than $|J_2|$, revealing that the nearest-neighbor AFM interactions play the dominant role.
The ratio $|J_2/J_1|<1/2$ obtained for all three compounds is also consistent with the N\'eel ground state of the classical square-lattice $J_1$--$J_2$ model~\cite{chandra1988Possible}.
The Ising-like CrF\(_4\) magnet with easy-axis anisotropy supports true long-range order at finite temperature.
The temperature-dependent magnetic specific heat is evaluated from the energy fluctuations, $C_v=(\langle E^2\rangle-\langle E\rangle^2)/(k_B T^2)$, using the magnetic parameters obtained above. 
The peak of the curve marks the antiferromagnetic-to-paramagnetic phase transition at the N\'eel temperature, as displayed in \cref{fig8}.
The resulting N\'eel temperature is 31~K for CrF\(_4\), comparable to the transition temperature of CrBr\(_3\) (34~K) monolayer~\cite{zhang2019Direct}.
For the XY-like VF\(_4\) and FeF\(_4\) monolayers, the negligible in-plane anisotropy suggests a Berezinskii--Kosterlitz--Thouless (BKT) magnetic transition.
The critical temperature $T_{\mathrm{C}}$ can be estimated from the BKT transition temperature $T_{\mathrm{BKT}}\approx 0.893|J_1| S^2/k_B$ of the nearest-neighbor classical square-lattice XY model~\cite{hasenbusch2005Twodimensional}, with $k_B$ the Boltzmann constant.
The computed $T_{\mathrm{C}}$ values are 9~K and 14~K for VF\(_4\) and FeF\(_4\), respectively.

\subsection{Strain engineering}
\begin{figure}[htbp]
	\centering
	\includegraphics[width=1\linewidth]{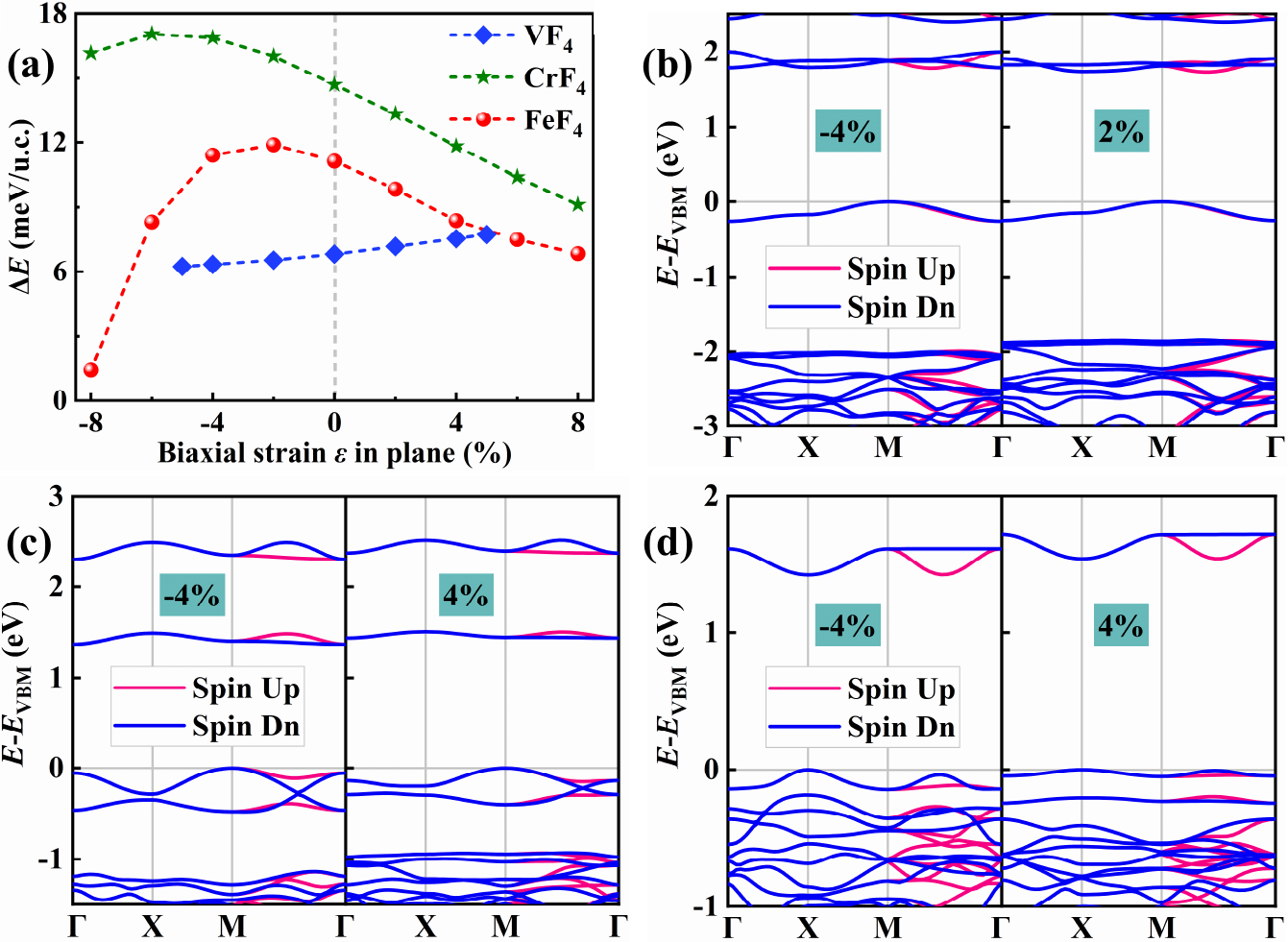}
	\caption
	{(a) Energy difference per unit cell between the FM and N\'eel-AFM configurations, $\Delta E=E_{\mathrm{FM}}-E_{\text{N\'eel}}$, as a function of biaxial strain for the \textit{M}F\textsubscript{4} monolayers.
	Spin-polarized band structures of the VF$_4$, CrF$_4$, and FeF$_4$ monolayers under biaxial strain: 
    (b) VF$_4$ at $-4\%$ and $+2\%$; (c) CrF$_4$ and (d) FeF$_4$ at $-4\%$ and $+4\%$.
     }
	\label{fig9}
\end{figure}

In experiment, 2D materials are commonly grown on substrates by chemical vapor deposition~\cite{liu2015CVD}.
The lattice mismatch and surface roughness of the substrate then impose a tensile or compressive strain~\cite{qin2020Substrates,li2023Liquid}.
We therefore examine whether an in-plane biaxial strain $\varepsilon$ can drive a magnetic phase transition in the \textit{M}F\textsubscript{4} monolayers.
\Cref{fig9}\sref{fig9}{a} shows the strain dependence of the energy difference between the FM and N\'eel-AFM configurations, where $\varepsilon>0$ ($\varepsilon<0$) denotes tensile (compressive) strain.
The N\'eel-type AFM state remains lower in energy than the FM state over the entire studied range: from $-5\%$ to $+5\%$ for VF\textsubscript{4} and from $-8\%$ to $+8\%$ for CrF\textsubscript{4} and FeF\textsubscript{4}.
For CrF\textsubscript{4} and FeF\textsubscript{4}, the energy difference between the FM and N\'eel-AFM configurations diminishes with increasing tensile strain, whereas VF\textsubscript{4} shows the opposite trend.
When the other four AFM configurations in \cref{fig2}\sref{fig2}{c--f} are also included, the N\'eel-type AFM state remains the lowest-energy configuration for VF\textsubscript{4} at $-4\%$ and $+2\%$ strain, and for CrF\textsubscript{4} and FeF\textsubscript{4} at $-4\%$ and $+4\%$ strain (see \cref{table4}).
The corresponding band structures retain a significant spin splitting along the $\Gamma$--M path, as shown in \cref{fig9}\sref{fig9}{b--d}.
Thus, for the magnetic configurations considered here, the altermagnetic character is preserved at these strains.
Because biaxial strain leaves the $D_{2d}$ symmetry unchanged, the $d$-wave spin splitting survives as long as the N\'eel order does; the strain calculations therefore primarily test the stability of the N\'eel ground state against the competing configurations.

\begin{table}[htbp]
\centering
\caption{Relative energies (in meV per formula unit) of the \textit{M}F\textsubscript{4} monolayers for the six spin configurations.
Values in parentheses are for $-4\%$ strain; those outside parentheses are for $+2\%$ (VF\textsubscript{4}) and $+4\%$ strains (CrF\textsubscript{4} and FeF\textsubscript{4}).
Energies are referenced to the N\'eel-AFM order.}
\vspace*{5pt}
\label{table4}
\renewcommand{\arraystretch}{1.5}   
\setlength{\abovecaptionskip}{10pt}
\setlength{\heavyrulewidth}{1.5pt}
\setlength{\lightrulewidth}{0.8pt}  
\begin{tabular}{L{1.9cm} M{2.0cm} M{2.0cm} M{2.0cm}}
    \toprule  
     &  $\mathbf{VF}_4$&   $\mathbf{CrF}_4$&   $\mathbf{FeF}_4$ \\
    \midrule
    \textbf{FM}&              3.58 (3.16)&    5.91 (8.45)&   4.19 (5.66)  \\
    \textbf{N\'eel}&          0.00 (0.00)&    0.00 (0.00)&   0.00 (0.00)  \\
    \textbf{Zigzag}&          1.73 (1.59)&    3.09 (4.55)&   1.61 (1.93)  \\
    \textbf{single-stripy}&   \midnum{1.90 (1.73)}&    \midnum{3.15 (4.69)}&   \midnum{1.60 (2.21)}  \\
    \textbf{double-stripy}&   \midnum{1.36 (1.44)}&    \midnum{3.03 (4.42)}&   \midnum{1.83 (2.11)}  \\
    \textbf{plaquette}&       1.36 (1.47)&    3.03 (4.43)&   1.86 (2.01)  \\
    \bottomrule
    \end{tabular} 
\end{table}

\subsection{Piezoelectric properties}
Piezoelectricity requires broken spatial inversion symmetry $\mathcal{P}$: an applied mechanical strain can then induce a net electric polarization, thereby coupling strain to polarization, i.e., an electromechanical coupling~\cite{sherrell2022Bright}.
In \textit{M}F\textsubscript{4} monolayers, inversion symmetry is broken by the crystallographically inequivalent F sites rather than by the presence of two chemically distinct anion species, as in Janus-type 2D altermagnets such as V\textsubscript{2}STeO~\cite{chang2025ValleyRelated}, V\textsubscript{2}SeTeO~\cite{zhu2024Multipiezo}, Cr\textsubscript{2}SO~\cite{guo2023Piezoelectric}, and Cr\textsubscript{2}SeO monolayers~\cite{khan2025Altermagnetism}.
They therefore exhibit an intrinsic piezoelectric response.
\begin{figure}[htbp]
	\centering
	\includegraphics[width=1\linewidth]{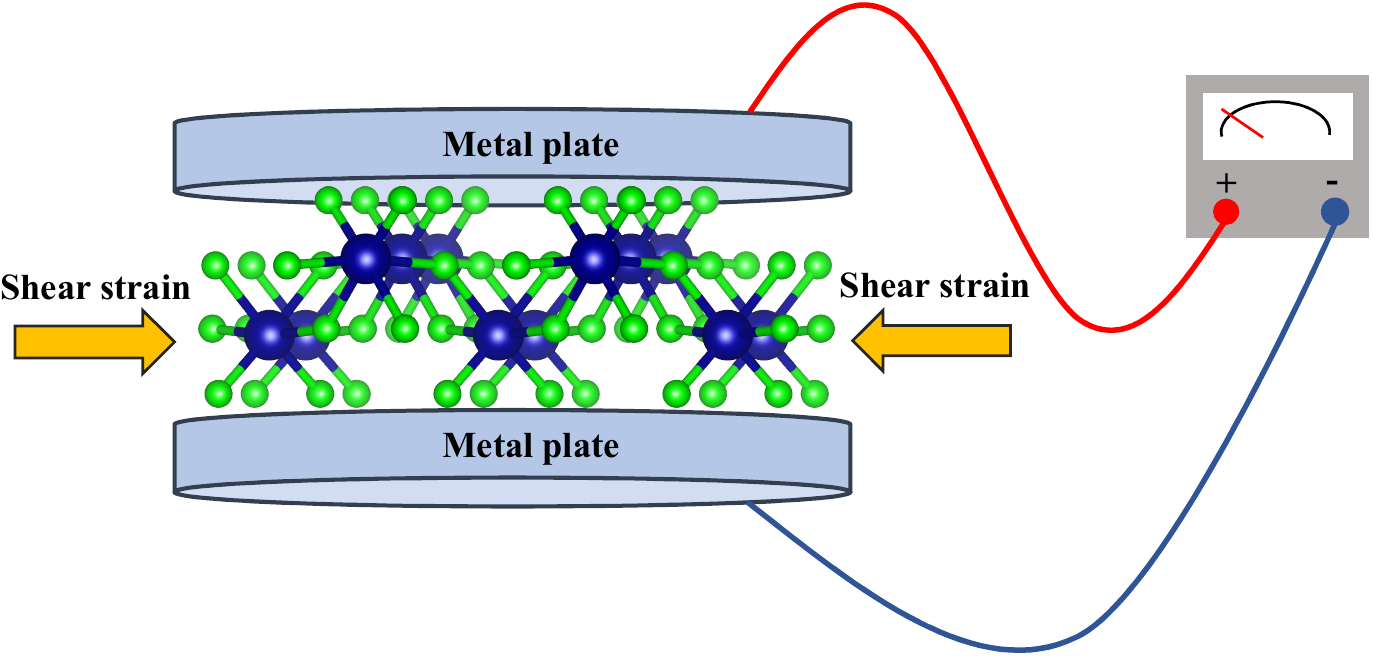}
	\caption
	{Schematic of the out-of-plane piezoelectric response induced by face-shear strain in the \textit{M}F\textsubscript{4} monolayers.}
	\label{fig10}
\end{figure}

The piezoelectric response is characterized by the third-rank piezoelectric stress tensor $e_{ijk}$,

\begin{align}
e_{ijk}&=  \frac {\partial P_i}  {\partial \varepsilon_{jk}}
=  e_{ijk}^{\mathrm{elc}}+ e_{ijk}^{\mathrm{ion}},
\end{align}
where \textit{i}, \textit{j}, and \textit{k} are Cartesian indices; $P_i$ is a polarization component; $\varepsilon_{jk}$ is the strain tensor; and $e_{ijk}^{\mathrm{elc}}$ and $e_{ijk}^{\mathrm{ion}}$ are the clamped-ion (electronic) contribution and ionic-relaxation contribution, respectively.
For in-plane strain, the $D_{2d}$ symmetry of the \textit{M}F\textsubscript{4} monolayers leaves a single independent piezoelectric component in Voigt notation, $e_{36}$.
A nonzero $e_{36}$ implies that an in-plane shear strain $\varepsilon_{xy}$ induces only an out-of-plane polarization $P_z$. 
The calculated $e_{36}$ values are $-27.51$, 9.35, and $-5.09$~pC/m for VF\textsubscript{4}, CrF\textsubscript{4}, and FeF\textsubscript{4}, respectively, so that VF\textsubscript{4} exhibits the largest magnitude.
In each compound, the electronic and ionic contributions have opposite signs: the electronic part dominates in CrF\(_4\) and FeF\(_4\), whereas the ionic part dominates in VF\(_4\).
\Cref{fig10} illustrates the mechanism, in which a shear strain generates an out-of-plane polarization.
Because the face-shear component \(e_{36}\) and the normal-strain component \(e_{31}\) both convert in-plane strain into the same out-of-plane polarization, their magnitudes are directly comparable.
The out-of-plane piezoelectric coefficient $|e_{36}|$ of the VF\textsubscript{4} monolayer is larger than those reported for the In\textsubscript{2}SSe monolayer ($e_{31}=13.0$~pC/m)~\cite{chen2019Symmetrybreaking} and the MoSTe multilayer ($e_{31}=11.9$~pC/m)~\cite{dong2017Large}.
Given their shear-mode piezoelectric response, the \textit{M}F\textsubscript{4} monolayers hold promise as building blocks for piezoelectric nanodevices.

\section{conclusions}
In summary, we have predicted a group of previously unreported square-lattice \textit{M}F\textsubscript{4} (\textit{M} = V, Cr, Fe) monolayers by combining CALYPSO structure searches with symmetry analysis and first-principles calculations.
Of the 210 low-energy \textit{TM}F\textsubscript{4} structures identified in our structure search, screening on symmetry criteria and on the magnetic ground state isolates only these three compounds, which constitute a new family of intrinsic $d$-wave altermagnets.
The N\'eel order of the two inequivalent \textit{M}F\textsubscript{6} sublattices, together with the $D_{2d}$ symmetry of the lattice, produces a spin splitting $\Delta S(\bm{k}) \propto \sin k_{x}a \, \sin k_{y}a$, with nodal lines along $\Gamma$--X and X--M.
Notably, relative to the $P4/mmm$ structures previously proposed for CrF\textsubscript{4} and FeF\textsubscript{4}~\cite{yorulmaz2026Stability}, the $P\bar{4}2_{1}m$ phases identified here lie 94.2 and 2.3~meV/f.u. lower in energy, respectively, demonstrating that $P\bar{4}2_{1}m$ is energetically favored over $P4/mmm$ for both monolayers.
The absence of imaginary phonon modes, the preservation of structural integrity over 6~ps of AIMD simulation at 300~K, and the strongly negative formation energies together suggest that these structures are experimentally accessible.

Among the three altermagnets, the CrF\textsubscript{4} monolayer stands out, exhibiting a pronounced nonrelativistic spin splitting of 103.80~meV along $\Gamma$--M.
Its out-of-plane easy axis (Ising-like) and magnetic anisotropy energy of 0.54~meV/cell support long-range order up to $T_{\mathrm{N}}=31$~K, further favoring spintronic applications.
VF\textsubscript{4} and FeF\textsubscript{4} are instead XY-like, with Berezinskii--Kosterlitz--Thouless transition temperatures estimated at 9 and 14~K, respectively.
The altermagnetic order survives biaxial strains for VF\textsubscript{4} at $-4\%$ and $+2\%$, and for CrF\textsubscript{4} and FeF\textsubscript{4} at $-4\%$ and $+4\%$.
Unlike Janus altermagnets, the \textit{M}F\textsubscript{4} monolayers intrinsically break inversion ($\mathcal{P}$) symmetry without requiring two chemically distinct anion species, which produces an out-of-plane piezoelectric response under in-plane shear strain.
VF\textsubscript{4} shows the largest response, with the piezoelectric coefficient $|e_{36}| = 27.51$~pC/m.
The coexistence of intrinsic altermagnetism and piezoelectricity in a single-anion monolayer offers a chemically simple materials platform for exploring coupled spin and electromechanical functionalities in two dimensions.
Whether the shear-induced polarization can be exploited to control the altermagnetic spin texture remains an open question; experimental realization of these monolayers would allow the predicted spin splitting and piezoelectric response to be tested directly.

\begin{acknowledgments}
We gratefully acknowledge the financial support of the Ministry of Science and Technology of the People's Republic of China (Grant No. 2022YFA1402704), the National Natural Science Foundation of China (Grants No. 12274187, No. 12247101, and No. 12374054), the Fundamental Research Funds for the Central Universities (Grant No. lzujbky-2024-jdzx06), and the Natural Science Foundation of Gansu Province (No. 22JR5RA389).
\end{acknowledgments}
The authors declare no competing financial interest.
\section*{Data Availability}
The data that support the findings of this study are not publicly available upon publication because it is not technically feasible and/or the cost of preparing, depositing, and hosting the data would be prohibitive within the terms of this research project.
The data are available from the corresponding author upon reasonable request.
\bibliography{MF4,bkMF4}
\end{document}